\pdfoutput=1
\documentclass[letterpaper,journal]{IEEEtran}

\usepackage{amsmath,amssymb,amsfonts}
\usepackage{algorithm}
\usepackage{algorithmic}
\usepackage{array}
\usepackage{booktabs}
\usepackage{graphicx}
\usepackage{multirow}
\usepackage{cite}
\usepackage{url}
\usepackage{xcolor}
\usepackage[hidelinks]{hyperref}

\graphicspath{{fig/}}

\begin{document}

\title{DynAI: Coupled Dynamic Behavior Synthesis for Frontier LLM System Simulation}

\author{Zhuoyuan~Yang$^{\dagger}$,
        Zengshi~Wang$^{\dagger}$,
        Wenbin~Liao,
        and~Jun~Han,~\IEEEmembership{Member,~IEEE}%
\thanks{$^{\dagger}$These authors contributed equally to this work.}%
\thanks{The authors are with the State Key Laboratory of Integrated Chips and Systems, Fudan University, Shanghai 200433, China (e-mail: \{zhuoyuanyang22, zswang23, wbliao24\}@m.fudan.edu.cn; junhan@fudan.edu.cn). \textit{(Corresponding author: Jun Han.)}}}

\markboth{PREPRINT, 2026}%
{Yang \MakeLowercase{\textit{et al.}}: DynAI: Coupled Dynamic Behavior Synthesis for Frontier LLM System Simulation}

\maketitle

\begin{abstract}
Frontier large language models (LLMs) increasingly rely on four coupled input- and state-dependent dynamic mechanisms: Mixture-of-Experts (MoE) token routing, cross-request Prefix KV reuse, Dynamic Sparse Attention page selection, and Speculative Decoding (SpecDec) with uncertain draft acceptance. Existing system simulators either omit these behaviors through static uniform abstractions or model them as decoupled per-token histograms, causing severe inaccuracies in load balance, memory bandwidth, and tail latency that distort architectural and deployment decisions. Collecting hardware execution traces on datacenter GPU clusters is equally impractical: frontier architectures evolve every few months, and hardware-bound traces cannot transfer to unbuilt hardware designs.

We present \textsc{DynAI}, a two-stage \emph{extract-then-synthesize} framework that decouples hardware-independent model behavior from hardware-specific timing backends for end-to-end four-dimensional dynamic simulation. Guided by an empirical study revealing sharp sensitivity asymmetries across quantization, on- versus off-policy sampling, and rejected speculative draft tokens, \textsc{DynAI-Extract} acquires compact coupled calibration pools from models up to 671B parameters on consumer 24\,GB GPUs using $O(N)$ fused sparse-attention kernels and layer-streaming execution. \textsc{DynAI-Synth} then calibrates a lightweight, conditionally coupled generative model that synthesizes million-token traces on CPUs at up to 318K\,tok/s, driving a stack-configurable multi-GPU HBM and High-Bandwidth Flash (HBF) cluster simulator through \textsc{DynAI-Bridge} without re-running the LLM. Evaluated across four frontier MoE models scaling to 671B parameters, \textsc{DynAI} reduces multi-GPU Expert-Parallel P99 step-latency error on pure-HBM clusters from $-44.2\%$ under uniform routing and $-11.9\%$ under decoupled histograms to $-2.3\%$. In tiered HBM--HBF design space exploration (DSE), the same hardware-independent traces preserve 100\% hardware-configuration ranking fidelity while exposing key cross-mechanism co-design bottlenecks.
\end{abstract}


\section{Introduction}
\label{sec:intro}

\IEEEPARstart{A}{s} frontier large language models (LLMs) scale toward trillions of parameters and dominate datacenter compute and memory budgets, system simulators have become indispensable for two architecture tasks that real-hardware profiling cannot replace. First, pre-silicon design space exploration (DSE) evaluates unbuilt architectures such as next-generation interconnects and tiered memory stacks. Second, pre-deployment planning sweeps large multi-node parallelism, batching, and SLA spaces that would otherwise consume tens of thousands of GPU-hours. In both tasks, the trustworthiness of any timing engine depends on the execution behaviors driving it: distorted behavioral inputs do not merely shift latency estimates by a few percent, but can corrupt architectural and deployment decisions.

Prior LLM serving simulators have made substantial progress along two complementary directions. Request-level and operator-profiled simulators, including Vidur~\cite{agrawal2024vidur}, ServeGen~\cite{xiang2026servegen}, BLIS~\cite{guhathakurta2027blis}, and TokenSim~\cite{wu2025tokensim}, accurately model arrival patterns, continuous batching, prefix scheduling, and kernel runtimes from external request workloads. Architecture- and graph-level simulators, such as STAGE~\cite{man2026stage}, ServeTwin~\cite{park2026servetwin}, SAS~\cite{zhou2026sas}, and LLMServingSim~2.0~\cite{cho2025llmservingsim2}, extend hardware timing and resource modeling to distributed collective graphs, disaggregated serving, sparse KV caching, and heterogeneous memory hierarchies. Across both camps, however, internal model dynamics are still abstracted via static schedules, analytical scaling rules, or decoupled per-token frequency histograms.

\begin{figure}[t]
\centering
\includegraphics[width=\columnwidth]{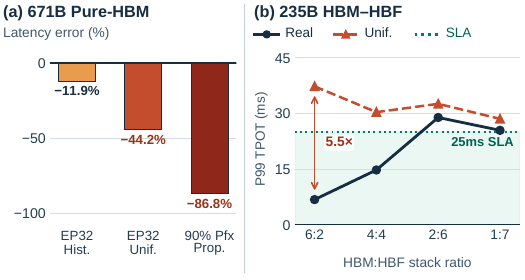}
\caption{Failure of static and decoupled behavioral abstractions relative to real execution traces. (a)~On 671B \texttt{DeepSeek-V3} over standard pure-HBM clusters, decoupled i.i.d.\ histograms and static uniform routing underestimate EP=32 P99 latency, while proportional 90\%-prefix scaling severely underestimates prefill latency. (b)~On 235B \texttt{Qwen3} in a tiered HBM--HBF simulator under a 25\,ms SLA, static uniform routing inflates \texttt{6:2} P99 TPOT by $5.5\times$, falsely failing SLA-compliant stacks and inverting the hardware ranking.}
\label{fig:intro_teaser}
\end{figure}

Frontier LLMs have moved decisively beyond static dense execution by adopting Multi-Head Latent Attention (MLA)~\cite{deepseek2024v2}, 128--256-expert Mixture-of-Experts (MoE)~\cite{deepseek2024v3,qwen2025qwen3}, dynamic sparse attention~\cite{tang2024quest,yuan2025nsa}, and speculative decoding (SpecDec)~\cite{leviathan2023speculative,li2024eagle}. Their performance is governed by four \emph{coupled} dynamic mechanisms that static or decoupled abstractions systematically break. First, token-dependent \textbf{MoE expert routing} exhibits strong request-topic concentration and temporal stickiness; uniform routing and even exact-marginal i.i.d.\ histograms erase this structure, masking Expert-Parallel (EP) straggler skew and expert cache locality. Second, stateful cross-request \textbf{Prefix KV reuse}~\cite{kwon2023vllm,zheng2024sglang} reduces prefill token count, yet proportional prefill scaling ignores that a short uncached suffix still activates most routed experts. Third, query-dependent \textbf{Dynamic Sparse Attention} selects only the top-$M$ KV pages per decode step, so its cache hit rate and off-tier traffic depend heavily on step-to-step page locality and shared-prefix overlap rather than sparsity ratio alone. Fourth, \textbf{Speculative Decoding} physically executes rejected draft tokens through every MoE router and sparse attention layer during parallel verification, generating weight and KV traffic that accepted-only models overlook. Because these mechanisms interact across compute, interconnect, and memory, ignoring their coupling mispredicts multi-GPU EP P99 step latency by up to $46.5\%$ and prefix-hit prefill latency by nearly $90\%$ on standard HBM clusters. In emerging tiered High-Bandwidth Memory paired with High-Bandwidth Flash (HBM--HBF) DSE~\cite{sandisk2025hbf}, the same omissions amplify time-per-output-token (TPOT) P99 errors past $4\times$ and directly invert optimal hardware selection (Fig.~\ref{fig:intro_teaser}).

Closing this behavioral modeling gap faces two root obstacles. First, \emph{intra-layer observability is missing}: public serving traces record only external request metadata such as arrival timestamps and token counts, whereas faithful four-dimensional simulation requires intra-layer execution states including router gates, query-dependent KV page masses, and rejected-token verification paths. Second, \emph{system DSE faces a velocity--resource dilemma}. Frontier LLM architectures evolve every few months, yet hardware-bound execution traces collected on today's clusters cannot transfer to unbuilt hardware. Conversely, provisioning 64 datacenter GPUs to profile every newly released 671B checkpoint creates a severe compute barrier for academic labs and early-stage architecture teams, leaving system DSE perpetually lagging behind frontier models.

To overcome both obstacles, we present \textbf{\textsc{DynAI}}, a two-stage \emph{extract-then-synthesize} framework that decouples hardware-independent model behavior from hardware-specific timing engines while bridging both into end-to-end four-dimensional dynamic simulation. Our key insight is \emph{mechanism-aware stratification}: the four dynamic mechanisms exhibit sharply asymmetric sensitivity to approximation. Prefix reuse is purely algorithmic and computable on CPUs, and Dynamic Sparse Attention is highly resilient to quantization and off-policy replay. By contrast, MoE routing and SpecDec verification require compact, on-policy high-precision calibration to preserve routing concentration, temporal stickiness, and rejected-token coupling. Guided by this principle, \textsc{DynAI} extracts compact coupled calibration pools on commodity 24\,GB GPUs, synthesizes scalable hardware-independent traces on CPUs, and drives a stack-configurable multi-GPU HBM--HBF cluster simulator. This paper makes three contributions:

\begin{enumerate}
\item \textbf{Empirical Characterization and Design Principles (Section~\ref{sec:audit}):} We dissect the bidirectional failures of static and decoupled abstractions and audit low-resource profiling shortcuts across Grouped-Query Attention (GQA) and MLA MoE models. Our study shows that naive 4-bit quantization degrades MoE routing while leaving Sparse Attention over $97\%$ intact, off-policy teacher forcing flattens Decode-MoE locality and bank skew while preserving Sparse KV cache hits, and rejected SpecDec draft tokens exhibit lower routing entropy, strong intra-window stickiness, and depth-stratified KV inflation. We further quantify why direct extraction alone cannot scale to million-token, multi-knob DSE.
\item \textbf{Two-Stage Acquisition and Coupled Synthesis Framework (Section~\ref{sec:design}):} We design \textsc{DynAI-Extract}, combining a unified 4-D trace schema, exact $O(N)$ fused GQA and MLA Triton Block-LSE kernels cutting 32K-context VRAM by up to $55.7\times$, and memory-hierarchy-aware FP8 streaming to profile up to 671B \texttt{DeepSeek-V3} in $12.67$\,GB peak VRAM on consumer 24\,GB GPUs. From these compact pools, \textsc{DynAI-Synth} calibrates a lightweight conditional-DAG surrogate---including a local sticky verification model achieving $0.89\%$ expert-union error---to synthesize million-token coupled traces on CPUs at 280K--318K\,tok/s without re-running the LLM.
\item \textbf{End-to-End 4-D Dynamic Simulation and Architectural Findings (Sections~\ref{sec:method}--\ref{sec:eval}):} Through \textsc{DynAI-Bridge}, we integrate all four coupled dynamics into a stack-configurable multi-GPU HBM--HBF cluster simulator across four frontier MoE models from 16B to 671B parameters. On standard pure-HBM clusters, \textsc{DynAI} cuts 671B EP P99 step-latency error from $-44.2\%$ under uniform routing and $-11.9\%$ under decoupled histograms to $-2.3\%$. Across tiered HBM--HBF configurations, it preserves 100\% hardware-ranking fidelity while exposing fundamental cross-mechanism co-design limits across SpecDec, Prefix caching, MoE routing, and Sparse Attention.
\end{enumerate}

\section{Background}
\label{sec:bg}

\begin{figure*}[t]
\centering
\includegraphics[width=\textwidth]{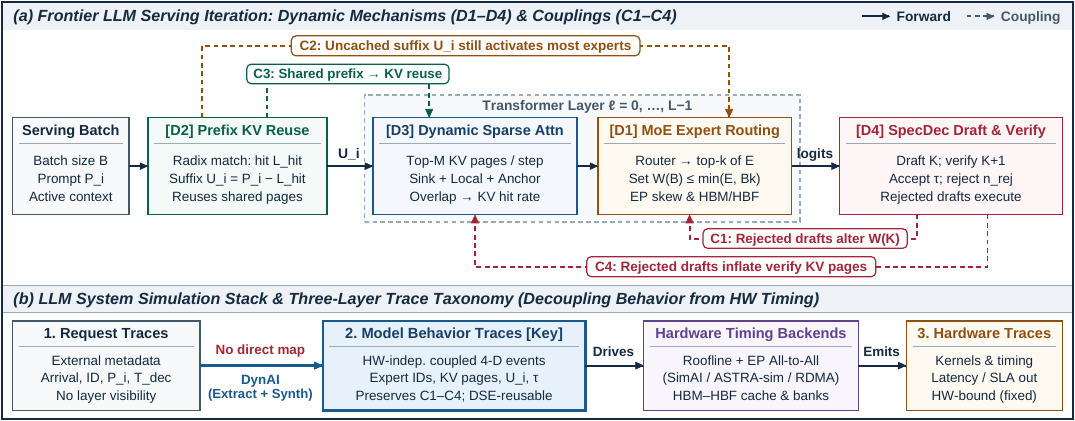}
\caption{Background overview. (a)~A frontier LLM serving iteration highlighting the four input- and state-dependent dynamic mechanisms (\textbf{D1--D4}) and their cross-dimensional couplings (\textbf{C1--C4}). (b)~The LLM system simulation stack and Three-Layer Trace Taxonomy: hardware-independent \emph{Model Behavior Traces} bridge external Request Traces and diverse hardware timing backends.}
\label{fig:bg_dynamics}
\end{figure*}

\subsection{Frontier LLM Inference Pipeline and Four Dynamic Mechanisms}
\label{sec:bg_four_dims}

Consider a serving batch of $B$ active requests on an $L$-layer frontier LLM with $E$ routed MoE experts per layer, activating top-$k$ experts per token, and a paged KV cache storing $g$ tokens per page. Each request~$i$ arrives with prompt length $P_i$, of which $L^{\text{hit}}_i \le P_i$ leading tokens may already reside in the KV cache. Every serving iteration traverses three execution stages (Fig.~\ref{fig:bg_dynamics}(a)): request entry and prefix cache lookup, forward propagation across $L$ Transformer layers alternating attention over paged KV caches with MoE feed-forward blocks, and token sampling or speculative draft-and-verify control flow. Four dynamic mechanisms (\textbf{D1--D4}) govern execution along this pipeline:

\subsubsection{MoE Expert Routing (D1)}
At each MoE layer, a router directs every token to its top-$k$ out of $E$ experts. Across a batch of $B$ tokens, the active expert working set $W(B)$---the number of distinct experts activated, at most $\min(E, Bk)$---determines total expert weight-fetch volume. Under EP, each GPU rank hosts $E/\text{EP}$ contiguous experts, so uneven token routing creates an All-to-All straggler ratio defined as the peak-to-mean token load across ranks. Under tiered memory such as HBM caching over HBF, temporal stickiness and request-topic concentration further govern HBM expert cache hit rates and flash bank contention.

\subsubsection{Prefix KV Reuse (D2)}
Given canonicalized token sequences, a Radix tree~\cite{zheng2024sglang} identifies the longest common prefix of length $L^{\text{hit}}_i$ shared with cached sessions. Only the remaining uncached suffix of length $U_i = P_i - L^{\text{hit}}_i$ executes prefill computation, while the cached prefix KV pages are globally reusable across concurrent requests.

\subsubsection{Dynamic Sparse Attention (D3)}
At each decode step, every query attends selectively to only the top-$M$ most important KV pages, typically combining attention sinks~\cite{xiao2024streamingllm}, a sliding local window, and query-dependent semantic anchor pages~\cite{tang2024quest,yuan2025nsa}. Two workloads with the same sparsity ratio can still exhibit markedly different cache hit rates and off-tier traffic depending on step-to-step Jaccard page overlap and whether selected anchor pages lie in shared prefix or request-private suffix regions.

\subsubsection{Speculative Decoding Uncertainty (D4)}
In each verification round with draft horizon $K$, a draft model or multi-token prediction head proposes $K$ candidate tokens. The target model verifies all $K{+}1$ positions in parallel and accepts $\tau \in [1, K{+}1]$ tokens, leaving $n_{\text{rej}} = K{+}1{-}\tau$ rejected tokens~\cite{leviathan2023speculative}. Although rejected tokens are logically discarded, they \emph{physically execute} through every MoE router and sparse attention layer during target verification, determining both the per-round verified expert union $W(K)$ and the fetched KV page set.

\subsection{LLM System Simulation and Trace Taxonomy}
\label{sec:bg_taxonomy}

To evaluate unbuilt architectures and large-scale serving configurations, an LLM system simulator couples a logical workload stream to hardware timing backends (Fig.~\ref{fig:bg_dynamics}(b)). These backends include compute Roofline models, collective network simulators for NVLink and RDMA EP All-to-All such as SimAI~\cite{wang2025simai} and ASTRA-sim~\cite{won2023astrasim2}, and stateful memory-hierarchy controllers modeling unified HBM caches and HBF flash bank queues. Because straggler barriers, cache hit rates, and bank queueing delays depend directly on per-step expert activations, KV page accesses, and verification windows, simulation fidelity hinges on the trace abstraction driving these backends.

LLM simulation studies span three trace layers that differ fundamentally in hardware dependence and observability (Fig.~\ref{fig:bg_dynamics}(b)):
\begin{itemize}
\item \textbf{Request Traces} record external serving metadata such as arrival timestamps, session identifiers, and prompt or output token counts~\cite{xiang2026servegen}. They are hardware-independent but provide no visibility into internal model control flow: $\text{Request} \not\Rightarrow \text{Exact Model Behavior}$.
\item \textbf{Model Behavior Traces} record hardware-independent logical execution decisions conditioned on input content and runtime state: per-layer top-$k$ MoE expert IDs, Prefix Radix shared pages and uncached suffix lengths $U_i$, per-step top-$M$ KV page IDs, and SpecDec acceptance outcomes $\tau$.
\item \textbf{Hardware Traces} record device-specific kernels, memory addresses, collective schedules, and completion timestamps. They are tightly coupled to the collection hardware, tensor layout, and serving runtime, preventing reuse across unbuilt memory-hierarchy or parallelism DSE targets.
\end{itemize}
Bridging external Request Traces to faithful, reusable \emph{Model Behavior Traces} is therefore the central requirement for accurate, hardware-independent DSE.

\section{Motivation}
\label{sec:audit}

Designing a practical dynamic trace framework requires answering three questions: where static and decoupled abstractions break, which low-resource profiling shortcuts preserve fidelity on 24\,GB GPUs, and why direct extraction alone cannot scale to large-scale DSE.

\begin{figure*}[t]
\centering
\includegraphics[width=\textwidth]{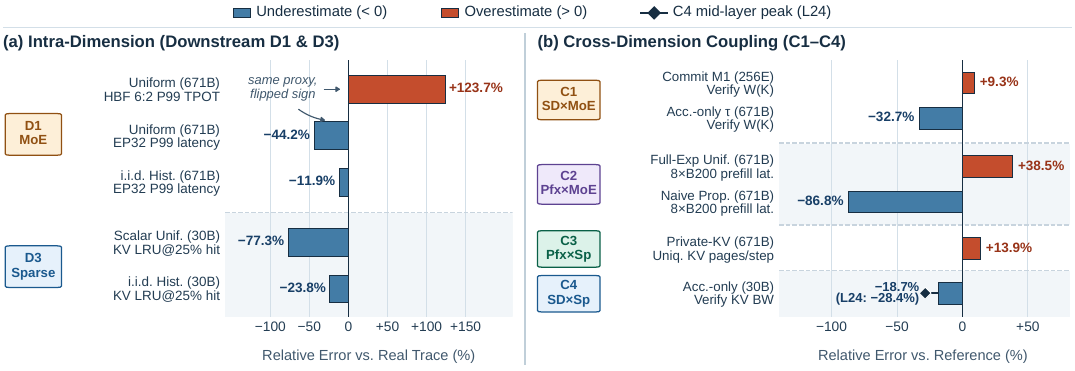}
\caption{Bidirectional failure spectrum of static and decoupled behavioral abstractions relative to real execution traces. (a)~Intra-dimension relative errors for the two downstream memory consumers: \textbf{D1} MoE routing on 671B \texttt{DeepSeek-V3} across pure-HBM and tiered HBM--HBF, and \textbf{D3} Dynamic Sparse Attention on 30B \texttt{Qwen3} at top-8 pages per step. (b)~Cross-dimension relative errors across \textbf{C1--C4}, illustrating how simplified proxies flip sign between severe underestimation and overestimation across mechanisms and hardware tiers.}
\label{fig:motiv_failure}
\end{figure*}

\subsection{Failure of Static and Decoupled Abstractions}
\label{sec:bg_coupling}

To avoid profiling internal states of rapidly evolving models, prior simulators typically substitute static or decoupled proxies such as uniform routing, exact-marginal i.i.d.\ histograms~\cite{man2026stage}, scalar sparsity ratios, proportional prefix scaling, or accepted-only SpecDec windows. As shown in Fig.~\ref{fig:bg_dynamics}(a), the four mechanisms partition by causal role into two \emph{upstream control and state drivers}---\textbf{D2} Prefix reuse and \textbf{D4} SpecDec verification---and two \emph{downstream layer-internal memory consumers}---\textbf{D1} MoE routing and \textbf{D3} Dynamic Sparse Attention. Fig.~\ref{fig:motiv_failure} shows how conventional abstractions break both within each downstream dimension and across the four upstream-to-downstream couplings. The resulting errors are \emph{bidirectional}: depending on the proxy and hardware bottleneck, the same simplified abstraction can flip from severe underestimation to severe overestimation, ruling out any fixed analytical correction.

\textbf{Intra-Dimension Structure Loss.}
Even within a single downstream mechanism, preserving only first-order aggregates such as mean load or sparsity ratio while discarding spatiotemporal structure destroys fidelity (Fig.~\ref{fig:motiv_failure}(a)):
\begin{itemize}
\item \textbf{D1 (MoE Routing):} Static \emph{uniform} routing simultaneously erases expert-load skew and access locality, producing opposite-sign failures on the exact same 671B model. On pure-HBM $\text{EP}{=}32$, synchronous All-to-All stragglers dominate, so erasing skew underestimates P99 step latency by $-44.2\%$. On tiered \texttt{6HBM:2HBF}, HBM cache misses and flash bank queues dominate, so erasing locality \emph{overestimates} P99 TPOT by $+123.7\%$ on 671B and up to $5.5\times$ on 235B, inverting hardware stack rankings (Fig.~\ref{fig:intro_teaser}(b)). Even STAGE-style \emph{exact-marginal i.i.d.\ histograms}~\cite{man2026stage} restore aggregate skew yet discard request-topic concentration and temporal stickiness, still underestimating EP=32 P99 latency by $-11.9\%$.
\item \textbf{D3 (Dynamic Sparse Attention):} Collapsing sparse attention to a \emph{scalar sparsity ratio} treats each step as a uniform random draw of $M$ pages, ignoring attention sinks, sliding local windows, and sticky semantic anchors. At identical top-8 sparsity on 30B \texttt{Qwen3}, this collapses step-to-step Jaccard overlap from $0.72$ to $0.11$ and underestimates \texttt{LRU@25\%} KV hit rate by $-77.3\%$, inflating cache misses by $7.5\times$. Even i.i.d.\ sampling from each request's \emph{exact empirical page histogram} breaks sliding-window continuity and still errs by $-23.8\%$. The same $-76.8\%$ to $-78.7\%$ uniform and $-23.8\%$ to $-32.2\%$ histogram shortfalls repeat across all four evaluated models whenever the cache holds at least one decode step.
\end{itemize}
By contrast, the upstream drivers \textbf{D2} and \textbf{D4} can already be tracked in isolation via exact Radix-tree matching~\cite{zheng2024sglang} or scalar acceptance rates~\cite{leviathan2023speculative}; their decisive distortion arises when decoupled from \textbf{D1} and \textbf{D3}.

\textbf{Cross-Dimensional Coupling Loss (C1--C4).}
Although four mechanisms admit six pairwise combinations, the $2{\times}2$ causal partition yields four directed logical couplings (\textbf{C1--C4}) from upstream drivers to downstream consumers. Exact prefix reuse is mathematically equivalent to recomputation and thus exerts no direct logical effect on SpecDec acceptance~$\tau$, while \textbf{D1} and \textbf{D3} reconverge at the hardware layer by contending for a unified HBM cache quota and HBF bank queues. Omitting any edge breaks a distinct physical interaction (Fig.~\ref{fig:motiv_failure}(b)):
\begin{enumerate}
\item \textbf{C1 ($\text{SpecDec} \times \text{MoE}$):} Rejected draft tokens are logically discarded yet \emph{physically execute} through every MoE router during parallel verification, creating a two-sided trap. Counting only the $\tau$ \emph{accepted tokens} omits those physical fetches and underestimates the per-round expert working set $W(K)$ by $-32.7\%$ on 671B. Conversely, substituting $K{+}1$ consecutive \emph{committed tokens}, denoted \texttt{M1}, \emph{overestimates} $W(K)$ by $+9.3\%$ on average because rejected drafts exhibit lower routing entropy and stronger intra-window stickiness (Section~\ref{sec:motiv_char}), skewing both bandwidth estimates and optimal draft horizon $K^*$.
\item \textbf{C2 ($\text{Prefix} \times \text{MoE}$):} A $90\%$ prefix hit eliminates $90\%$ of prefill FLOPs, yet the remaining short uncached suffix still fans out across $72\%$--$97\%$ of all routed experts, shifting prefill abruptly from compute-bound to \emph{weight-bandwidth-bound}. Naive \emph{proportional scaling} therefore underestimates 671B prefill latency by $-86.8\%$, whereas assuming \emph{full-expert uniform} activation overshoots by $+38.5\%$; on tiered memory, bank queueing further caps realized time-to-first-token (TTFT) savings.
\item \textbf{C3 ($\text{Prefix} \times \text{Sparse}$):} Semantic anchor pages landing inside a cached shared prefix are globally reusable across concurrent requests. Modeling each request's sparse accesses as \emph{private KV pages} erases this shared--private boundary, overcounting the active unique KV-page working set by $+13.9\%$ on 671B and by $+13.0\%$ to $+14.3\%$ across all four scales, blinding the simulator to shared-prefix cache protection under tight HBM budgets.
\item \textbf{C4 ($\text{SpecDec} \times \text{Sparse}$):} Parallel verification also causes rejected draft tokens to fetch extra, non-overlapping KV pages. An \emph{accepted-only} model omits these reads, underestimating verify-pass Sparse KV bandwidth by $-18.7\%$ on average and up to $-28.4\%$ in middle layers, while overstating tight-cache \texttt{LRU@10\%} hit rate by up to $+22.1$\,pp and masking verification cache pollution.
\end{enumerate}

Because these bidirectional errors cannot be patched with simple analytical heuristics, faithful simulation requires capturing coupled behaviors directly from real weights---raising the question of which low-resource profiling shortcuts actually preserve fidelity.

\begin{figure*}[t]
\centering
\includegraphics[width=\textwidth]{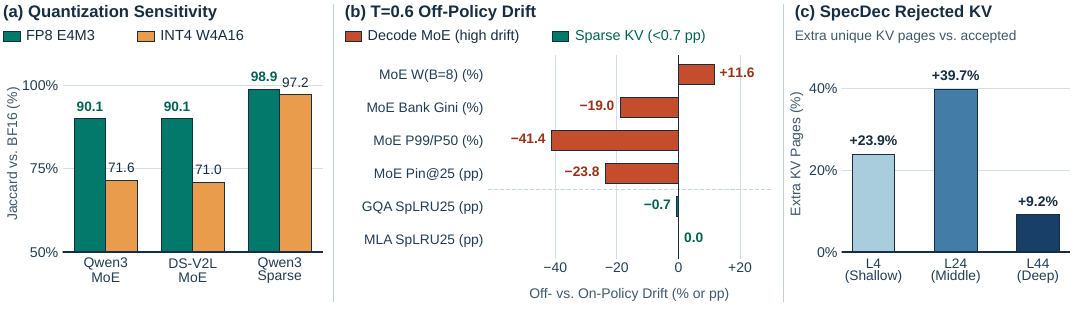}
\caption{Empirical characterization of low-resource acquisition shortcuts. (a)~Quantization sensitivity against BF16: blockwise FP8 preserves $90.1\%$ MoE routing and $98.9\%$ Sparse KV page Jaccard, whereas RTN INT4 degrades MoE routing to $71.0\%$--$71.6\%$ while leaving Sparse Attention at $97.2\%$. (b)~Paired long-decode audit: off-policy teacher forcing severely distorts async-staggered Decode-MoE locality and skew, whereas $\ge 25\%$ Sparse KV LRU remains within $<0.7$\,pp on both GQA and MLA. (c)~Real verify-pass instrumentation of \texttt{Qwen3-30B-A3B} with \texttt{Qwen3-0.6B}: rejected draft tokens inflate unique KV pages over accepted tokens strongly by layer depth.}
\label{fig:guardrails}
\end{figure*}

\subsection{Empirical Characterization of Low-Resource Acquisition}
\label{sec:motiv_char}

Profiling every newly released 671B checkpoint on 64 datacenter GPUs is impractical for most architecture teams, and hardware-bound traces cannot transfer to unbuilt hardware. A natural alternative is to profile checkpoints on commodity 24\,GB GPUs using aggressive quantization, single-pass off-policy teacher forcing, or accepted-only offline proxies. To identify when these shortcuts preserve fidelity, we run controlled audits on a GQA MoE model (\texttt{Qwen3-30B-A3B}), an MLA MoE model (\texttt{DeepSeek-V2-Lite}), and real SpecDec verification rounds from the Doubleword calibration dataset.

\textbf{Observation~1 (Quantization Sensitivity: MoE vs.\ Sparse).}
\emph{MoE routing degrades sharply under aggressive low-bit quantization, whereas Dynamic Sparse Attention stays nearly intact.} Comparing on-the-fly blockwise FP8 and Group-128 round-to-nearest (RTN) INT4 against native BF16 (Fig.~\ref{fig:guardrails}(a)), Sparse Attention's Top-8 KV page Jaccard reaches $98.9\%$ under FP8 and stays at $97.2\%$ even under RTN INT4. Top-$M$ page selection aggregates coarse attention mass across entire 16-token blocks and absorbs mild weight noise. By contrast, MoE Top-$k$ gating depends on fine-grained margins across 64--128 experts: FP8 preserves $90.1\%$ Jaccard on both models, whereas RTN INT4 drops to $71.0\%$--$71.6\%$. \emph{Takeaway:} Extract MoE routing in native BF16 or block-128 FP8, while Sparse Attention tolerates low-bit extraction.

\textbf{Observation~2 (On-Policy vs.\ Off-Policy Decoding).}
\emph{At serving temperature $T{=}0.6$, single-pass off-policy teacher forcing flattens Decode-MoE locality and bank skew, whereas long-decode Sparse Attention remains stable even after generation trajectories diverge.} Teacher-forcing an existing dataset response avoids sequential autoregressive steps, so we run a paired long-decode audit with 1.5K--2.0K prompts and 256--512 decode tokens under async-staggered batching (Fig.~\ref{fig:guardrails}(b)). For \emph{Decode-MoE}, external reference text exhibits broader topic and lexical spread than the model's own sampled stream, pushing hardware metrics toward flatter access: $W(B{=}8)$ increases by $+11.6\%$, while HBF Bank P99/P50 skew drops by $-41.4\%$ and \texttt{Static-Pin@25\%} falls by $-23.8$\,pp. For \emph{Sparse Attention}, even in the late decode tail where sampled and reference outputs diverge, \texttt{LRU@25\%} drifts by only $-0.7$\,pp on GQA and $+0.04$\,pp on MLA because attention sinks, the local sliding window, and structural anchors dominate reuse regardless of exact wording. \emph{Takeaway:} Calibrate Decode-MoE on-policy at $T{=}0.6$; off-policy replay suffices for Sparse Attention on $\ge 25\%$ caches, while tighter caches are covered at no extra cost by the on-policy pool already collected for MoE.

\textbf{Observation~3 (Rejected SpecDec Draft Tokens).}
\emph{Offline target logits accurately predict SpecDec token yield, but rejected draft tokens differ statistically from committed tokens and must be modeled explicitly during synthesis.} On \texttt{Qwen3-30B} with \texttt{Qwen3-0.6B}, offline simulation from Top-32 target logits~\cite{leviathan2023speculative} matches real acceptance length within $4.5\%$, yet omits the internal paths of rejected drafts. Across the Doubleword verification rounds, substituting each $(K{+}1)$-token verify window with consecutive committed tokens under \texttt{M1} paradoxically \emph{overestimates} $W(K)$ by $+9.26\%$ on average. Rejected drafts exhibit lower routing entropy---$6.53$ versus $6.75$ bits---and share $29\%$--$33\%$ intra-window expert stickiness $p_{\text{intra}}$ with preceding tokens. Meanwhile, real verify-pass hooks on \texttt{Qwen3-30B} show that rejected drafts inflate unique KV pages unevenly by layer depth, adding $+23.9\%$ in shallow, $+39.7\%$ in middle, and $+9.2\%$ in deep layers (Fig.~\ref{fig:guardrails}(c)), ruling out a single global multiplier. \emph{Takeaway:} Stage~1 records only Top-32 target logits at zero extra kernel cost without co-running a draft model, whereas Stage~2 synthesizes rejected-draft MoE routes via intra-window stickiness and local history for \textbf{C1} and Sparse KV inflation via a three-band depth profile for \textbf{C4}.

\subsection{Why Extraction Alone Cannot Scale to DSE}
\label{sec:motiv_summary}

Even with the low-resource guardrails above, directly extracting raw traces for every simulation run cannot support large-scale DSE, for three reasons:
\begin{enumerate}
\item \textbf{Throughput and Memory Wall:} Local on-policy extraction of 200 sequences on 235B \texttt{Qwen3} takes $110.7$\,min on $2{\times}\text{RTX~3090}$, meaning a one-million-token capture would require roughly 72 hours. Even single-pass streaming replay of 200 sequences on 671B \texttt{DeepSeek-V3} takes $36.9$\,min to scan the $641.3$\,GB FP8 checkpoint; scaling directly to million-token captures overflows host RAM for intermediate activations and KV caches, forcing repeated disk scans.
\item \textbf{Loop-Replay Distortion:} Naively looping a 200-request trace to simulate long serving runs corrupts cache locality. On natural end-of-sequence (EOS) \texttt{DeepSeek-V3} pools, modulo-wrapping short sequences onto a 128-step window replays identical tokens $4.5\times$ and artificially inflates \texttt{LRU@50\%} by $+11.3$\,pp.
\item \textbf{Counterfactual Sweep Inflexibility:} DSE sweeps not only hardware ratios such as EP degree and HBM:HBF balance, but also workload and algorithmic knobs including prefix hit rate, SpecDec horizon $K$, context length up to 32K, and domain mix. A raw capture locks in a single operating point; changing $K$ or prefix share alters rejected-token and anchor-page trajectories and would force re-running the LLM.
\end{enumerate}

Meanwhile, bootstrap resampling confirms that a compact $11$--$21$\,MB calibration pool of $N_{\text{cal}}{=}200$ sequences already bounds 95\% sampling uncertainty below $2\%$. This asymmetry motivates \textsc{DynAI}'s two-stage \emph{extract-then-synthesize} architecture: Stage~1 pays the extraction cost \emph{once} under Section~\ref{sec:motiv_char}'s guardrails to acquire a compact calibration pool, while Stage~2 overcomes all three scaling walls on CPUs in seconds while preserving Section~\ref{sec:bg_coupling}'s four-dimensional coupled fidelity (Table~\ref{tab:stratification}).

\begin{table}[t]
\centering
\caption{Mechanism-Aware Blueprint Derived from Section~\ref{sec:audit}}
\label{tab:stratification}
\scriptsize
\setlength{\tabcolsep}{2.4pt}
\resizebox{\columnwidth}{!}{%
\begin{tabular}{@{}lcccc@{}}
\toprule
\textbf{Mechanism} & \textbf{INT4 / Off-Pol.\ Safe?} & \textbf{Cpl.} & \textbf{Stage 1: Extract (3090)} & \textbf{Stage 2: Synth (CPU)} \\
\midrule
\textbf{D1} MoE & No / No & C1, C2 & FP8/BF16 on-policy & AR(1) sticky + Dirichlet \\
\textbf{D2} Prefix & N/A (exact) & C2, C3 & CPU Radix engine & Suffix $U_i$ / shared IDs \\
\textbf{D3} Sparse & Yes / $\ge$25\% & C3, C4 & $O(N)$ Block-LSE & Sink+Local+Anchor \\
\textbf{D4} SpecDec & No / No & C1, C4 & On-policy Top-32 logits & Sticky MoE + 3-band KV \\
\bottomrule
\end{tabular}}
\end{table}

\section{DynAI System Design}
\label{sec:design}

\subsection{Architecture Overview and 4-D Trace Schema}
\label{sec:overview}

\begin{figure*}[t]
\centering
\includegraphics[width=\textwidth]{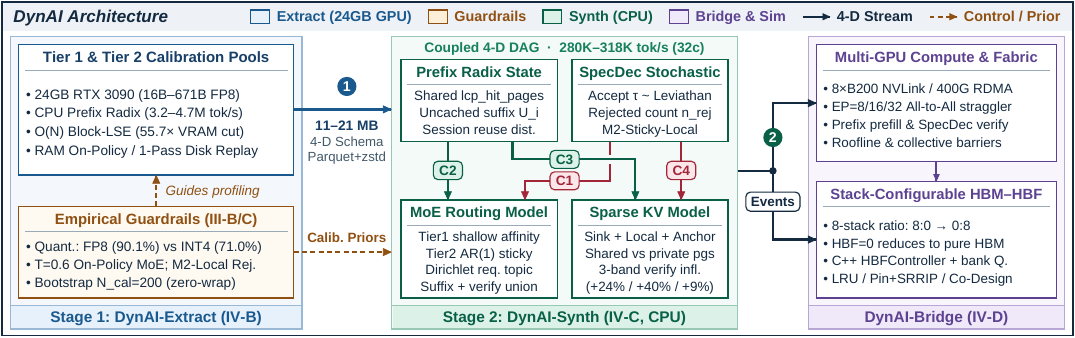}
\caption{End-to-end architecture of \textsc{DynAI}. Guided by the empirical guardrails of Section~\ref{sec:audit}, Stage~1 (\textsc{DynAI-Extract}) acquires a compact 4-D calibration pool on consumer 24\,GB GPUs, Stage~2 (\textsc{DynAI-Synth}) synthesizes scalable traces on CPUs via a conditionally coupled DAG surrogate, and \textsc{DynAI-Bridge} feeds the hardware-independent event stream into a stack-configurable multi-GPU HBM--HBF cluster simulator.}
\label{fig:arch}
\end{figure*}

Fig.~\ref{fig:arch} illustrates \textsc{DynAI}'s two-stage \emph{extract-then-synthesize} pipeline connected to our cluster simulator via \textsc{DynAI-Bridge}, separating one-time profiling from scalable DSE trace generation:
\begin{itemize}
\item \textbf{Stage~1---\textsc{DynAI-Extract} (Section~\ref{sec:extractor})} runs \emph{once} per checkpoint on 24\,GB GPUs under the empirical guardrails of Section~\ref{sec:motiv_char} and Table~\ref{tab:stratification}, distilling a 16B--671B model into a compact calibration pool.
\item \textbf{Stage~2---\textsc{DynAI-Synth} (Section~\ref{sec:surrogate})} fits a conditional-DAG surrogate and synthesizes million-token traces on CPUs, overcoming the scaling walls of direct extraction in Section~\ref{sec:motiv_summary} while preserving the four-dimensional coupled fidelity required by Section~\ref{sec:bg_coupling}.
\item \textbf{Execution Backend---\textsc{DynAI-Bridge} (Section~\ref{sec:surr_bridges})} maps the hardware-independent event stream into a stack-configurable multi-GPU HBM--HBF cluster simulator without re-running the LLM.
\end{itemize}

\textbf{Unified 4-D Trace Schema.}
Stages~1 and~2 communicate through a hardware-independent binary schema storing Parquet metadata alongside zstd-compressed layer blobs and provenance tags. Each record captures purely logical execution decisions: per-layer top-$k$ expert IDs, canonical Radix prefix-hit lengths $L_i^{\text{hit}}$, top-$M$ sparse KV page IDs, and offline Top-32 logits. Decoupling these logical traces from parallelism layout, batching, and memory hierarchy lets a single calibration pool transfer across arbitrary hardware targets.

\subsection{DynAI-Extract: Low-Resource Acquisition}
\label{sec:extractor}

Guided by Section~\ref{sec:motiv_char} and Table~\ref{tab:stratification}, Stage~1 addresses two orthogonal bottlenecks on commodity 24\,GB GPUs: eliminating unnecessary GPU compute and quadratic activation memory within each dynamic mechanism, and streaming multi-hundred-billion-parameter checkpoints across the host--GPU memory hierarchy without sacrificing BF16 or FP8 routing fidelity.

\subsubsection{Mechanism-Specific Low-Cost Extractors}
\label{sec:ext_mech}

Because MoE top-$k$ expert IDs (\textbf{D1}) and SpecDec Top-32 target logits (\textbf{D4}) are already produced by router gates and \texttt{lm\_head} during standard forward passes, Stage~1 records them via lightweight zero-overhead hooks. By contrast, \textbf{D2} and \textbf{D3} require dedicated designs to avoid wasted GPU compute and $O(N^2)$ activation memory:

\textbf{Pure-CPU Canonical Prefix Engine (D2).}
Prefix reuse is a deterministic sequence-matching problem independent of model weights, so Stage~1 offloads it entirely to multi-core CPUs. Incoming multi-turn requests undergo canonical prompt serialization that preserves structured fields such as tool definitions across model chat formats. After parallel tokenization, a block-granular Radix tree with block size $g$ emits shared prefix page intervals $\mathcal{P}^{\text{shared}}_i$ and uncached suffix lengths $U_i$ in $O(\sum P_i)$ time with zero GPU involvement.

\textbf{Exact $O(N)$ Fused Block-LSE Kernels (D3).}
Extracting page-level attention mass by materializing the $N{\times}N$ attention score matrix requires $O(N^2)$ VRAM and immediately exhausts 24\,GB GPUs at long contexts. Extending FlashAttention-2's online tiling~\cite{dao2024flashattention2}, we design fused GQA and MLA Triton kernels that compute exact attention outputs while maintaining two log-sum-exp (LSE) accumulators wholly in on-chip SRAM. Specifically, each kernel tracks the row-wise global normalizer $m_q = \log \sum_{j \le q} \exp(s_{q,j})$ and the per-page block accumulator $\ell_{q,p} = \log \sum_{j \in \mathcal{I}_p, j \le q} \exp(s_{q,j})$ over key indices $\mathcal{I}_p = [pg, (p{+}1)g)$. A single fused pass outputs the exact aggregated page attention mass
\begin{equation}
M_{q,p} = \exp(\ell_{q,p} - m_q), \quad \sum_{p=0}^{\lfloor q/g \rfloor} M_{q,p} = 1,
\label{eq:block_lse}
\end{equation}
eliminating quadratic score storage with zero mathematical approximation. To support both mainstream attention architectures, the GQA kernel reduces page masses across query heads grouped per KV head, whereas the MLA kernel~\cite{deepseek2024v2,deepseek2024v3} natively handles decoupled content and shared positional dimensions with latent-group reduction without expanding KV caches back to full heads.

\subsubsection{Memory-Hierarchy-Aware Streaming}
\label{sec:ext_streaming}

Let $|\mathcal{W}|$ denote the checkpoint footprint and $C_{\text{VRAM}}, C_{\text{RAM}}$ the available GPU VRAM and host DRAM capacities. When $|\mathcal{W}| > C_{\text{VRAM}}$, Stage~1 selects among three capacity-aware streaming regimes summarized in Table~\ref{tab:extract_regimes}. For FP8 checkpoints on GPUs lacking native FP8 Tensor Cores, weights remain stored and transferred in compressed block-FP8 format and are dequantized on-the-fly in VRAM only for active operators, halving host-memory and PCIe bandwidth pressure.

\textbf{Layer-First and Expert Streaming.}
For medium-scale BF16 checkpoints requiring no dequantization, Stage~1 executes \emph{breadth-first Layer-First streaming}. Hidden states for a chunk of requests reside in host DRAM while one layer's weights stream into VRAM via pinned-memory asynchronous double buffering, amortizing each layer transfer across $B$ requests and overlapping I/O with compute. Under tighter VRAM limits, an \emph{Expert-by-Expert} mode streams only the active expert subset per step.

\textbf{RAM-Resident On-Policy Streaming.}
When compressed weights and batch KV caches fit jointly in host DRAM, Stage~1 performs multi-step autoregressive on-policy decoding without disk stalls, with multiple GPUs sharing a single read-only pinned weight copy in host RAM to avoid memory duplication. To maximize PCIe transfer efficiency, pinned KV caches adopt a \emph{sequence-major layout} $[S_{\max}, B, H_{\text{kv}}, D]$ instead of standard batch-major $[B, H_{\text{kv}}, S_{\max}, D]$. At decode step $t$, the active prefix slice $[:s_t]$ is contiguous in physical memory, enabling asynchronous PCIe DMA prefetching on a dedicated copy stream rather than strided synchronous host copies.

\textbf{Single-Pass Disk-Streaming Replay with Local Verification.}
When checkpoint weights exceed host DRAM, autoregressive per-token streaming would re-scan the entire checkpoint from disk at every step, incurring $O(T_{\text{dec}} \cdot |\mathcal{W}|)$ disk I/O. Stage~1 reduces disk I/O to a \emph{single} $O(|\mathcal{W}|)$ layer-by-layer scan by decoupling token generation from internal-state extraction: on-policy responses are collected from a version-locked target endpoint and replayed in one streamed pass through local weights. Within each MoE layer, all experts remain in VRAM in compressed FP8 while batch tokens are grouped by expert ID so each active expert is dequantized \emph{at most once per layer}; shallow Tier~1 prefill hidden states are freed immediately after layer $L_{\text{shallow}}$. Finally, the \texttt{lm\_head} pass checks local Top-$k$ agreement and perplexity against the sampled tokens, providing a built-in quantitative bound on serving-stack drift.

\begin{table}[t]
\centering
\caption{Memory-Hierarchy-Aware Streaming Regimes in \textsc{DynAI-Extract}}
\label{tab:extract_regimes}
\scriptsize
\setlength{\tabcolsep}{2.8pt}
\resizebox{\columnwidth}{!}{%
\begin{tabular}{@{}llll@{}}
\toprule
\textbf{Regime} & \textbf{Condition} & \textbf{Key Mechanism} & \textbf{Disk I/O} \\
\midrule
\textbf{1.} Layer/Exp. & $|\mathcal{W}|{>}C_{\text{VRAM}}$ (BF16) & Breadth-first async double-buf. & $O(|\mathcal{W}|)$/pass \\
\textbf{2.} RAM On-Pol. & $|\mathcal{W}|{+}|\text{KV}|{<}C_{\text{RAM}}$ & Shared RAM + seq-major KV DMA & None \\
\textbf{3.} Disk Replay & $|\mathcal{W}|{>}C_{\text{RAM}}$ (FP8) & 1-pass batched dequant + check & $O(|\mathcal{W}|)$ once \\
\bottomrule
\end{tabular}}
\end{table}

\subsection{DynAI-Synth: Conditionally Coupled Surrogate}
\label{sec:surrogate}

Addressing the three scaling walls of Section~\ref{sec:motiv_summary}, \textsc{DynAI-Synth} converts Stage~1's calibration pool into a compact \texttt{SurrogateProfile} for pure-CPU synthesis, breaking the throughput and memory wall. Zero-wrap variable-length calibration in Section~\ref{sec:surr_cal} eliminates loop-replay distortion, while our explicit conditional-coupling DAG in Section~\ref{sec:surr_dag} enables multi-knob counterfactual DSE sweeps while preserving the intra-dimension structure and \textbf{C1--C4} coupling fidelity established in Section~\ref{sec:bg_coupling}.

\subsubsection{Tiered Zero-Leakage Calibration}
\label{sec:surr_cal}

To balance vocabulary coverage against extraction cost while preventing evaluation leakage, calibration is stratified into two tiers:
\begin{itemize}
\item \textbf{Tier~1: Shallow-Layer Prefill Pool.} Captures token-level shallow MoE routing affinity for frequent vocabulary IDs alongside frequency backoff buckets, requiring execution only through the first $L_{\text{shallow}}$ MoE layers.
\item \textbf{Tier~2: On-Policy Decode Pool.} Partitioned into prompt- and session-disjoint calibration and held-out splits, with pool size $N_{\text{cal}}$ chosen via bootstrap resampling to bound sampling uncertainty (Section~\ref{sec:method_models}). All surrogate parameters are fitted solely on the calibration split.
\end{itemize}

For each MoE layer $\ell$, Stage~2 fits global and per-domain routing marginals $\mathbf{p}_{d}^{(\ell)}$, empirical step-to-step stickiness $p_{\text{stick}}^{(\ell)}$, and a request-level Dirichlet topic prior paired with sharpening exponent $\gamma^{(\ell)}$ and stickiness scale $\eta^{(\ell)}$. To prevent short natural-EOS responses from triggering the loop-replay inflation identified in Section~\ref{sec:motiv_summary}, parameter fitting replaces naive modulo-wrapping with \emph{variable-length masking} and \emph{zero-wrap domain-interleaved continuous-batching streams} inside calibration cross-validation, jointly matching active expert count $W(B)$, cache hit rate, and bank Gini.

\subsubsection{Explicit Conditional-Coupling DAG}
\label{sec:surr_dag}

Directly estimating a monolithic four-dimensional joint distribution over high-cardinality expert IDs and KV page IDs from a compact calibration pool is intractable due to the curse of dimensionality. Following the $2\times 2$ causal partition in Section~\ref{sec:bg_coupling}, \textsc{DynAI-Synth} adopts a first-order bipartite conditional factorization:
\begin{equation}
\begin{aligned}
&P(\text{MoE}, \text{Sparse}, \text{Prefix}, \text{SpecDec}) \\
&\quad \approx P(\text{Prefix})\, P(\text{SpecDec}) \\
&\quad \;\; \cdot P(\text{MoE} \mid \text{Prefix}, \text{SpecDec}) \\
&\quad \;\; \cdot P(\text{Sparse} \mid \text{Prefix}, \text{SpecDec}),
\end{aligned}
\label{eq:bipartite_dag}
\end{equation}
where MoE and Sparse conditionals are further conditioned on request domain $d$. Exact prefix caching is mathematically equivalent to recomputation and adds no direct logical edge to SpecDec acceptance, while omitting a direct logical $\text{MoE} \leftrightarrow \text{Sparse}$ edge keeps calibration compact and allows per-coupling attribution. All four mechanisms still interact jointly at the hardware layer through shared HBM cache quotas and HBF bank queues (Section~\ref{sec:surr_bridges}).

Algorithm~\ref{alg:synth} realizes Eq.~\eqref{eq:bipartite_dag} via four explicit conditional edges. For request~$i$ at layer~$\ell$, let $\mathcal{P}^{\text{shared}}_i = \{0,\dots,\lfloor L^{\text{hit}}_i/g\rfloor - 1\}$ denote its cached shared prefix pages, $\mathcal{E}_{i,t}^{(\ell)}$ its top-$k$ MoE experts at step~$t$, and $\mathcal{E}_{\text{ver}, r}^{(\ell)}, \mathcal{K}_{\text{ver}, r}^{(\ell)}$ the verified expert and KV page sets in SpecDec round~$r$ with accepted length $\tau_r$:
\begin{enumerate}
\item \textbf{Prefix $\to$ MoE (C2):} Given Radix-tree hit length $L^{\text{hit}}_i$, prefill MoE routing executes strictly over the $U_i = P_i - L^{\text{hit}}_i$ uncached suffix tokens using Tier~1 shallow token affinity and Tier~2 deep marginals.
\item \textbf{Prefix $\to$ Sparse (C3):} The Sparse Attention surrogate decomposes each step's Top-$M$ pages into four calibrated components: the attention sink at page~0, a four-page sliding local window, sticky semantic anchors, and novel anchors. Anchor selection is conditioned on the Prefix Radix state $\mathcal{P}^{\text{shared}}_i$ via the calibrated shared-prefix anchor share $s_{\text{pfx}}^{(\ell)}$, assigning globally reusable IDs to prefix anchors and request-private IDs to suffix anchors, with dynamic context-length ratio extrapolation beyond the calibration decode horizon.
\item \textbf{SpecDec $\to$ MoE (C1):} In each verification round with horizon $K$, accepted length $\tau_r$ is drawn from a Markov-persistent Leviathan acceptance chain~\cite{leviathan2023speculative}, while the $n_{\text{rej},r} = K{+}1{-}\tau_r$ rejected drafts augment the round's expert union via \textbf{\texttt{M2-Sticky-Local}}. Rather than sampling rejected tokens i.i.d.\ from committed marginals, each rejected slot copies an expert from the preceding verify-window token with calibrated intra-window stickiness $p_{\text{intra}}$ and otherwise draws from a depth-stratified mixture $(1{-}\lambda_{\text{req}})\,\mathbf{p}_d^{(\ell)} + \lambda_{\text{req}}\,P_{\text{req}}$ over the request's rolling local expert history $P_{\text{req}}$, capturing both the lower routing entropy and local clustering found in Observation~3.
\item \textbf{SpecDec $\to$ Sparse (C4):} Each rejected draft token inflates the round's fetched KV page set using depth-stratified verify-pass inflation factors $\rho_{\text{band}(\ell)}$ across shallow, middle, and deep layer bands, scaled dynamically by $n_{\text{rej},r}/\bar{n}_{\text{rej}}$.
\end{enumerate}

\begin{algorithm}[t]
\caption{Conditionally Coupled Pure-CPU Trace Synthesis}
\label{alg:synth}
\begin{algorithmic}[1]
\REQUIRE Calibrated \texttt{SurrogateProfile} $\Theta$, RequestSpec $(d, P_i, T_{\text{dec}}, L^{\text{hit}}_i, K)$
\STATE Compute shared prefix pages $\mathcal{P}^{\text{shared}}_i \leftarrow [0, \lfloor L^{\text{hit}}_i/g \rfloor)$ and uncached suffix $U_i \leftarrow P_i - L^{\text{hit}}_i$
\STATE \textbf{[C2]} Synthesize prefill MoE routes on $U_i$ suffix tokens (Tier~1 shallow affinity + Tier~2 marginals)
\FOR{each MoE layer $\ell$}
  \STATE Sample request topic prior $\mathbf{q}_{i}^{(\ell)} \leftarrow (1{-}w)\,\text{norm}((\mathbf{p}_d^{(\ell)})^{\gamma^{(\ell)}}) + w\,\text{Dir}(\alpha \mathbf{p}_d^{(\ell)})$
  \STATE Generate AR(1) sticky decode expert sequence $\mathcal{E}_{i,0\dots T_{\text{dec}}-1}^{(\ell)}$ with stickiness $\eta^{(\ell)} p_{\text{stick}}^{(\ell)}$
\ENDFOR
\FOR{each Sparse layer $\ell$ and decode step $t$}
  \STATE \textbf{[C3]} Sample Sink, Local-4, and Sticky Anchor pages conditioned on $\mathcal{P}^{\text{shared}}_i$ (shared vs.\ private IDs)
\ENDFOR
\IF{SpecDec enabled ($K > 0$)}
  \STATE Sample round acceptance lengths $\tau_r \in [1, K{+}1]$ and $n_{\text{rej}, r} = K{+}1{-}\tau_r$
  \STATE \textbf{[C1]} Augment $\mathcal{E}_{\text{ver}, r}^{(\ell)}$ for $n_{\text{rej}, r}$ tokens via \texttt{M2-Sticky-Local} ($p_{\text{intra}}, P_{\text{req}}$)
  \STATE \textbf{[C4]} Inflate $\mathcal{K}_{\text{ver}, r}^{(\ell)}$ by depth-band ratio $\rho_{\text{band}(\ell)} \cdot (n_{\text{rej}, r} / \bar{n}_{\text{rej}})$
\ENDIF
\RETURN Coupled event stream $(\mathcal{E}, \mathcal{K}, \mathcal{P}^{\text{shared}}, \tau)$
\end{algorithmic}
\end{algorithm}

\subsection{DynAI-Bridge: Stack-Configurable Cluster Execution}
\label{sec:surr_bridges}

Because \textsc{DynAI-Synth} emits logical hardware-independent events---expert IDs, shared or private KV page IDs, and verification round boundaries---a single execution interface drives arbitrary hardware configurations without re-extraction. \textsc{DynAI-Bridge} couples this event stream to a unified multi-GPU cluster simulator built on SimAI~\cite{wang2025simai} that jointly models per-GPU Tensor Core Roofline compute, intra-node NVLink and inter-node RDMA EP All-to-All straggler barriers, and a stack-configurable 8-stack HBM--HBF memory hierarchy per GPU.

Setting the per-GPU HBF stack count to zero directly recovers a standard pure-HBM multi-GPU cluster, whereas allocating one or more HBF stacks activates SimAI's stateful C++ \texttt{HBFController} and \texttt{HbmCalibratedModel}. In tiered configurations, MoE weights and KV pages share a unified byte-quota HBM cache backed by HBF flash channel and bank queues with per-stage latency instrumentation. The bridge supports three selectable cache policies: standard \textbf{Pure LRU}; \textbf{Pin+SRRIP}, which pairs calibration-guided hot-expert pinning with 2-bit scan-resistant SRRIP~\cite{jaleel2010srrip}; and \textbf{Co-Design}, which adds Shared-Prefix KV reservation and SpecDec Verify Cache Bypass so unconfirmed draft fetches do not pollute the HBM replacement queue.

\section{Experimental Methodology}
\label{sec:method}

\subsection{Experimental Platform}
\label{sec:method_hw}

All Stage~1 extraction runs on a commodity workstation equipped with two 24\,GB NVIDIA RTX~3090 GPUs and 566\,GiB host DRAM; per-model GPU counts and peak VRAM footprints are reported in Table~\ref{tab:models}. Stage~2 trace synthesis and C++ cluster simulations run on 32-core Intel Xeon Platinum 8462Y+ CPU nodes. All extraction scripts, calibrated surrogate profiles, and simulator configurations are publicly available at \url{https://github.com/yzy1851169/DynAI}.

\subsection{Models, Workloads, and Calibration Setup}
\label{sec:method_models}

Table~\ref{tab:models} summarizes our four evaluated MoE models spanning $42\times$ parameter scale across both GQA and MLA architectures. All calibration and held-out workloads come from four agentic and coding benchmarks---\texttt{appworld}, \texttt{browsecompplus}, \texttt{swebench}, and \texttt{tau2}---comprising 200 on-policy decode sequences at $T{=}0.6$, partitioned into 160 calibration and 40 held-out requests, alongside 1,000 shallow-layer prefills. Bootstrap resampling confirms that $N_{\text{cal}}{=}200$ sequences keeps 95\% sampling uncertainty below $2\%$ across MoE routing, Sparse Attention, and SpecDec statistics.

For SpecDec calibration, \texttt{Qwen3-30B-A3B} uses offline Leviathan simulation~\cite{leviathan2023speculative} against its paired \texttt{Qwen3-0.6B} draft model with acceptance rate $\alpha{=}0.737$ at $T{=}0.6$. For the remaining three models without a locally hosted matched draft checkpoint, we apply the empirical acceptance prior from the Doubleword verification dataset covering 48,829 rounds ($\alpha{=}0.600$) and sweep serial draft latency over $t_{\text{draft}} \in \{0.65, 1.50\}$\,ms per token, spanning fast CUDA-Graphed and conservative small-draft overheads.

\begin{table*}[t]
\centering
\caption{Evaluated Frontier MoE Models, Low-Resource RTX~3090 Extraction Paths, and Local Verification (16B--671B)}
\label{tab:models}
\scriptsize
\setlength{\tabcolsep}{4.2pt}
\resizebox{\textwidth}{!}{%
\begin{tabular}{@{}lcccccccl@{}}
\toprule
\textbf{Model} & \textbf{Params (Act.)} & \textbf{Arch / Precision} & \textbf{Exp. / KV Pg.} & \textbf{RTX~3090 Extraction Route} & \textbf{GPUs} & \textbf{Peak VRAM} & \textbf{Wall Time} & \textbf{Local Parity Check} \\
\midrule
DeepSeek-V2-Lite & 16B (2.4B) & 27L, 64E top-6, MLA BF16 & 17.3\,MB / 18.4\,KB & Layer-First / Expert-Stream & 1 & 1.31 / 0.41\,GB & 19.9\,s\textsuperscript{*} & Cos 0.9991, Top-1 94.3\% vs HF \\
Qwen3-30B-A3B & 30B (3.3B) & 48L, 128E top-8, GQA BF16 & 9.4\,MB / 32.0\,KB & Layer-First / Expert-Stream & 1 & 1.77 / 0.61\,GB & 46.5\,s\textsuperscript{*} & Cos 0.9996, Top-1 100.0\% vs HF \\
Qwen3-235B-A22B & 235B (22B) & 94L, 128E top-8, GQA FP8 & 18.9\,MB / 32.0\,KB & 100\% Local RAM On-Policy & 2 & $\sim$8.3\,GB/GPU\textsuperscript{$\dagger$} & 110.7\,min & 100\% local on-policy \\
DeepSeek-V3 & 671B (37B) & 61L, 256E top-8+1S, MLA FP8 & 44.0\,MB / 18.4\,KB & 61L Stream API-Replay & 1 & \textbf{12.67\,GB} & 36.9\,min & \textbf{80.83\%} Top-1, \textbf{98.10\%} Top-5, \textbf{99.89\%} Top-32, \textbf{1.80} PPL \\
\bottomrule
\end{tabular}}
\\[2pt]
\raggedright\scriptsize \textsuperscript{*}Single-pass 16-request streaming benchmark; 235B and 671B report full 200-sequence calibration pool times. \textsuperscript{$\dagger$}Active working VRAM per GPU during prefill and decode.
\end{table*}

\subsection{Target Multi-GPU HBM--HBF Cluster Model}
\label{sec:method_backends}

We model a multi-GPU cluster of 8$\times$B200 HGX nodes with a stack-configurable 8-stack HBM--HBF memory hierarchy per GPU in SimAI. Each GPU delivers $1,575$ effective TFLOPS and eight memory stacks configurable from \texttt{8HBM:0HBF} through \texttt{0HBM:8HBF}, where setting the HBF stack count to zero recovers a standard pure-HBM node with $8.0$\,TB/s HBM3E per GPU ($64$\,TB/s and $1,536$\,GB aggregate per 8-GPU node). Intra-node $\text{EP}{=}8$ communicates over $900$\,GB/s NVLink with an $8\,\mu$s barrier, while multi-node $\text{EP} \in \{16, 32\}$ communicates over $400$\,Gbps RDMA with a $15\,\mu$s barrier. Under non-zero HBF stack counts, each GPU activates SimAI's C++ \texttt{HBFController} and \texttt{HbmCalibratedModel} with fractional HBM capacity $e_{\text{frac}} \in \{1.0, 0.75, 0.50, 0.25, 0.125, 0.0\}$ shared across MoE experts and KV pages. Pure decode evaluates batches of $B \in \{8, 32\}$ distinct held-out requests, whereas high-throughput mixed batches of $B \in \{256, 1024\}$ combine 32 distinct requests contributing 8- or 32-token chunks per step.

\section{Evaluation}
\label{sec:eval}

Our evaluation examines \textsc{DynAI} across three stages: framework efficiency and surrogate fidelity on held-out workloads (Section~\ref{sec:eval_holdout}), multi-GPU modeling accuracy in the pure-HBM \texttt{8HBM:0HBF} configuration (Section~\ref{sec:eval_pure_hbm}), and tiered HBM--HBF stack sweeps evaluating configuration-ranking fidelity and cross-mechanism co-design limits (Sections~\ref{sec:eval_hbf_fidelity}--\ref{sec:eval_hbf_coupling}).

\subsection{Framework Efficiency and Surrogate Fidelity}
\label{sec:eval_holdout}

\begin{figure}[t]
\centering
\includegraphics[width=\columnwidth]{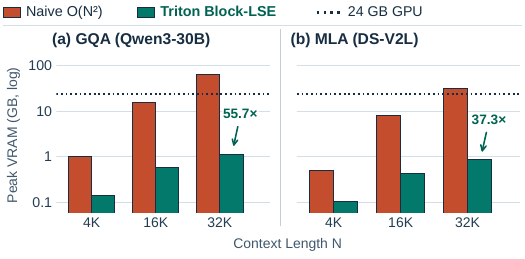}
\caption{Peak VRAM scaling of fused $O(N)$ Triton Block-LSE kernels versus naive $O(N^2)$ attention-matrix materialization on an RTX~3090. At 32K context, Block-LSE cuts VRAM by $55.7\times$ on GQA and $37.3\times$ on MLA, staying well below the 24\,GB ceiling.}
\label{fig:block_lse}
\end{figure}

\textbf{Stage~1 Acquisition Efficiency and Verification.}
Fig.~\ref{fig:block_lse} and Table~\ref{tab:models} verify that \textsc{DynAI-Extract} acquires faithful 16B--671B calibration pools within commodity 24\,GB RTX~3090 VRAM:
\begin{itemize}
\item \textbf{Prefix and $O(N)$ Block-LSE Overhead:} On 32 CPU cores, canonical tokenization reaches $3.23$--$4.74$\,M\,tok/s and exact Radix deduplication completes in 20--22\,s. Validated against an FP32 full-matrix reference on real 4K-context BF16 tensors, our fused Triton Block-LSE kernels achieve $10^{-6}$ maximum page-mass error while cutting 32K-context peak VRAM by \textbf{$55.7\times$} on GQA, from $65.5$ to $1.18$\,GB, and \textbf{$37.3\times$} on MLA, from $32.8$ to $0.88$\,GB (Fig.~\ref{fig:block_lse}).
\item \textbf{16B--671B Streaming and Local Parity:} On 16B and 30B BF16 models, Layer-First streaming cuts peak VRAM by $24.0\times$--$34.4\times$ and Expert-by-Expert reaches up to $100.5\times$, with asynchronous prefetch hiding over $96.9\%$ of disk I/O while matching native HuggingFace execution to $0.9991$--$0.9996$ cosine similarity. At frontier FP8 scale, 235B \texttt{Qwen3} runs 100\% local on-policy decoding on two RTX~3090 GPUs in $110.7$\,min, while 671B \texttt{DeepSeek-V3} streams on a single RTX~3090 in \textbf{$12.67$\,GB} peak VRAM and $36.9$\,min. Its local FP8 cross-check confirms \textbf{$98.10\%$ Top-5} and \textbf{$99.89\%$ Top-32} agreement with $1.80$ perplexity (PPL), bounding serving-stack drift tightly (Table~\ref{tab:models}).
\end{itemize}

\begin{figure}[t]
\centering
\includegraphics[width=\columnwidth]{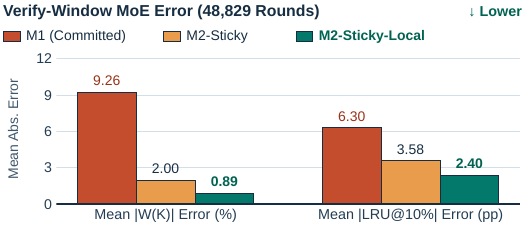}
\caption{Prompt-disjoint validation of \texttt{M2-Sticky-Local} on the Doubleword SpecDec verification rounds. Combining intra-window stickiness with per-request history cuts mean $|W(K)|$ error from $9.26\%$ under \texttt{M1} to $0.89\%$ and mean $|\text{LRU@10\%}|$ error from $6.30$\,pp to $2.40$\,pp.}
\label{fig:rejected}
\end{figure}

\textbf{Stage~2 Holdout and Rejected-Token Fidelity.}
Table~\ref{tab:holdout} evaluates \textsc{DynAI-Synth} on the 40 held-out requests across all four models. Continuous-batching calibration removes short-response self-wrapping, driving \texttt{LRU@50\%} error down to $+0.16$\,pp on 671B \texttt{DeepSeek-V3} and $+0.01$\,pp on 235B \texttt{Qwen3}. Across all four scales, $W(B{=}8)$ error stays within $3.1\%$--$5.0\%$, \texttt{Static-Pin@25\%} within $2.6$\,pp, and Bank Gini within $\pm 0.017$ of ground truth. Once calibrated, pure-CPU synthesis generates 1.024M decode tokens in $3.22$--$3.66$\,s on 32 Xeon cores, reaching \textbf{280K--318K\,tok/s}. For SpecDec rejected-token synthesis in Fig.~\ref{fig:rejected}, prompt-disjoint evaluation on the Doubleword verification rounds shows that \texttt{M2-Sticky-Local} cuts mean $|W(K)|$ error from $9.26\%$ under \texttt{M1} and $2.00\%$ under stickiness alone down to \textbf{$0.89\%$}, while reducing mean $|\text{LRU@10\%}|$ error from $6.30$\,pp to \textbf{$2.40$\,pp}.

\begin{table*}[t]
\centering
\caption{Unseen 40-Request Holdout Fidelity, HBM--HBF 4-Tier Closed-Loop Error, and 32-Core Pure-CPU Throughput}
\label{tab:holdout}
\scriptsize
\setlength{\tabcolsep}{4.0pt}
\resizebox{\textwidth}{!}{%
\begin{tabular}{@{}lccccccc@{}}
\toprule
\textbf{Model} & \textbf{$W(B{=}8)$ Err} & \textbf{LRU@50\% Err} & \textbf{Pin@25\% Err} & \textbf{Bank Gini (Real/Surr)} & \textbf{4-Tier Mean TPOT Err} & \textbf{Mean / P99 Rank} & \textbf{CPU Synth (32c)} \\
\midrule
DeepSeek-V2-Lite (16B) & $+3.87\%$ & $-4.61$\,pp & $-1.70$\,pp & $0.249$ / $0.262$ & $-17.3\%$ to $+2.4\%$ & \textbf{PASS / PASS} & 315,472 tok/s \\
Qwen3-30B-A3B (30B) & $+4.97\%$ & $+1.65$\,pp & $-2.62$\,pp & $0.577$ / $0.574$ & $-10.9\%$ to $+12.6\%$ & \textbf{PASS / PASS} & 317,744 tok/s \\
Qwen3-235B-A22B (235B) & $+3.28\%$ & \textbf{$+0.01$\,pp} & $-0.61$\,pp & $0.448$ / $0.443$ & \textbf{$-0.0\%$ to $+2.5\%$} & \textbf{PASS / PASS} & 280,175 tok/s \\
DeepSeek-V3 (671B) & $+3.12\%$ & \textbf{$+0.16$\,pp} & $+1.50$\,pp & $0.404$ / $0.421$ & \textbf{$-6.9\%$ to $+0.9\%$} & \textbf{PASS / PASS} & 287,525 tok/s \\
\bottomrule
\end{tabular}}
\end{table*}

\subsection{Pure-HBM Multi-GPU Modeling Accuracy (\texttt{8HBM:0HBF})}
\label{sec:eval_pure_hbm}

\begin{figure*}[t]
\centering
\includegraphics[width=\textwidth]{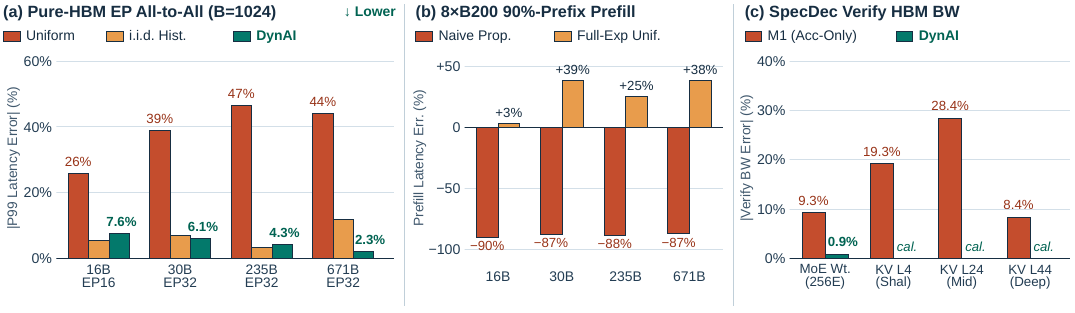}
\caption{Head-to-head modeling accuracy on pure-HBM (\texttt{8HBM:0HBF}) 8$\times$B200 multi-GPU clusters. (a)~Multi-node EP All-to-All P99 step-latency error at $B{=}1024$: Static Uniform errs up to $-46.5\%$ and STAGE-style i.i.d.\ histograms err by $-11.9\%$ on 671B, whereas \textsc{DynAI} holds $-2.3\%$. (b)~8$\times$B200 90\%-prefix-hit MoE prefill error: naive proportional scaling underestimates latency by $-86.8\%$ to $-89.7\%$. (c)~SpecDec verification HBM bandwidth error: \texttt{M1} errs by $9.26\%$ on MoE weights and $-18.7\%$ mean on Sparse KV, compared to $0.89\%$ for \textsc{DynAI} \texttt{M2-Sticky-Local}.}
\label{fig:pure_hbm}
\end{figure*}

We first configure our cluster model with zero HBF stacks (\texttt{8HBM:0HBF}) and evaluate four trace abstractions---\textbf{Real Holdout}, \textbf{\textsc{DynAI} Coupled}, \textbf{Decoupled i.i.d.\ Histogram}, and \textbf{Static Uniform}---on 8$\times$B200 HGX clusters (Fig.~\ref{fig:pure_hbm} and Table~\ref{tab:pure_hbm}). The decoupled i.i.d.\ histogram samples from the exact calibration-set marginal without temporal or topic correlation, representing prior histogram-based simulators such as STAGE~\cite{man2026stage} and TokenSim~\cite{wu2025tokensim}.

\begin{table*}[t]
\centering
\caption{Pure-HBM Multi-GPU Accuracy: EP All-to-All ($B{=}32$ Pure Decode \& $B{=}1024$ Chunked Mixed) and 8$\times$B200 90\%-Prefix Prefill}
\label{tab:pure_hbm}
\scriptsize
\setlength{\tabcolsep}{3.6pt}
\resizebox{\textwidth}{!}{%
\begin{tabular}{@{}lcccccccccc@{}}
\toprule
\multirow{2}{*}{\textbf{Model (EP / Fabric)}} & \multicolumn{4}{c}{\textbf{EP Straggler Ratio Err ($B{=}32$ / $B{=}1024$)}} & \multicolumn{3}{c}{\textbf{Pure-HBM P99 Lat. Err ($B{=}1024$)}} & \multicolumn{3}{c}{\textbf{8$\times$B200 90\%-Hit Prefill (ms / Err)}} \\
\cmidrule(lr){2-5}\cmidrule(lr){6-8}\cmidrule(lr){9-11}
 & \textbf{Real Strag.} & \textbf{DynAI} & \textbf{i.i.d.\ Hist} & \textbf{Uniform} & \textbf{DynAI} & \textbf{i.i.d.\ Hist} & \textbf{Uniform} & \textbf{Coupled} & \textbf{Naive Prop.} & \textbf{Full Unif.} \\
\midrule
16B DS-V2L (EP16, RDMA) & 1.81$\times$ / 1.67$\times$ & $-4.5\%$ / $-9.2\%$ & $-2.1\%$ / $-6.5\%$ & $-16.1\%$ / $-34.8\%$ & $-7.6\%$ & $-5.6\%$ & $-25.8\%$ & 0.44\,ms & 0.04\,ms ($-89.7\%$) & 0.45\,ms ($+2.9\%$) \\
30B Qwen3 (EP32, RDMA) & 2.68$\times$ / 2.35$\times$ & $-6.0\%$ / $-6.5\%$ & $-8.1\%$ / $-7.9\%$ & $-34.0\%$ / $-52.0\%$ & \textbf{$-6.1\%$} & $-7.0\%$ & $-39.0\%$ & 0.65\,ms & 0.08\,ms ($-87.2\%$) & 0.91\,ms ($+38.7\%$) \\
235B Qwen3 (EP32, RDMA) & 2.65$\times$ / 2.38$\times$ & $-4.3\%$ / $-2.9\%$ & $-2.4\%$ / $-0.7\%$ & $-33.1\%$ / $-52.6\%$ & \textbf{$-4.3\%$} & $-3.2\%$ & $-46.5\%$ & 2.84\,ms & 0.34\,ms ($-88.1\%$) & 3.55\,ms ($+24.9\%$) \\
671B DS-V3 (EP32, RDMA) & 2.75$\times$ / 2.42$\times$ & \textbf{$-3.4\%$ / $+0.5\%$} & $-12.4\%$ / $-10.4\%$ & $-35.2\%$ / $-50.9\%$ & \textbf{$-2.3\%$} & $-11.9\%$ & $-44.2\%$ & 7.38\,ms & 0.97\,ms ($-86.8\%$) & 10.22\,ms ($+38.5\%$) \\
\bottomrule
\end{tabular}}
\end{table*}

Three pure-HBM findings stand out:
\begin{enumerate}
\item \textbf{Multi-GPU EP All-to-All Straggler and P99 Latency:} At $\text{EP}{=}32$ over four RDMA-connected nodes, real routing skew creates $2.35\times$--$2.75\times$ mean straggler ratios and reaches $4.05\times$ at P99 on 671B. Static Uniform underestimates straggler load by $-50.9\%$ to $-52.6\%$ and P99 step latency by $-39.0\%$ to $-46.5\%$. On 671B \texttt{DeepSeek-V3}, where group-limited sigmoid routing induces strong domain and request clustering, even an exact-marginal i.i.d.\ histogram underestimates EP=32 straggler load by $-10.4\%$ and P99 latency by $-11.9\%$. By preserving request-topic concentration and temporal stickiness, \textsc{DynAI} cuts 671B EP=32 error to \textbf{$+0.5\%$ straggler and $-2.3\%$ P99 latency}, outperforming i.i.d.\ histograms by $5.2\times$ and uniform routing by $19\times$.
\item \textbf{90\%-Prefix-Hit MoE Prefill Regime Shift:} On an 8$\times$B200 node, a 90\% prefix hit still activates $72.1\%$--$97.2\%$ of all experts across the remaining uncached suffix, shifting prefill from compute-bound to \emph{HBM weight-bandwidth-bound}. Naive proportional scaling therefore underestimates prefill latency by \textbf{$-86.8\%$ to $-89.7\%$}, predicting $0.97$\,ms instead of $7.38$\,ms on 671B, whereas Full-Expert Uniform overestimates latency by $+24.9\%$ to $+38.7\%$.
\item \textbf{SpecDec Verification HBM Bandwidth:} On the Doubleword verification rounds, \texttt{M1} mispredicts MoE weight read bandwidth by $9.26\%$ on average versus \textbf{$0.89\%$} for \texttt{M2-Sticky-Local}. On real \texttt{Qwen3-30B} verify-pass traces, omitting rejected KV pages causes \texttt{M1} to underestimate pure-HBM Sparse KV bandwidth by $-18.7\%$ on average and up to $-28.4\%$ in middle layers, while overestimating tight-cache \texttt{LRU@10\%} hit rate by $+13.9$ to $+22.1$\,pp.
\end{enumerate}

\subsection{Tiered HBM--HBF Closed-Loop Fidelity and SLA Reversal}
\label{sec:eval_hbf_fidelity}

\begin{figure*}[t]
\centering
\includegraphics[width=\textwidth]{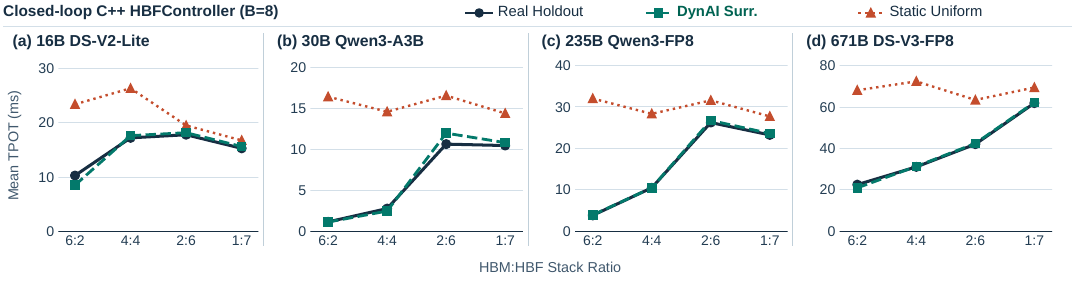}
\caption{Tiered HBM--HBF closed-loop C++ \texttt{HBFController} fidelity across all four model scales. \textsc{DynAI} matches held-out Mean TPOT within $2.5\%$ on 235B and $-6.9\%$ to $+0.9\%$ on 671B, achieves exact Mean and P99 configuration ranking across all four models, and reproduces the non-monotonic \texttt{1HBM:7HBF} $<$ \texttt{2HBM:6HBF} channel-parallelism crossover.}
\label{fig:hbf_fidelity}
\end{figure*}

We next sweep the per-GPU HBF stack allocation across four tiered ratios from \texttt{6:2} to \texttt{1:7} using the \emph{exact same} hardware-independent \textsc{DynAI} traces to evaluate behavior under high memory-tier sensitivity (Fig.~\ref{fig:hbf_fidelity}).

\begin{figure}[t]
\centering
\includegraphics[width=\columnwidth]{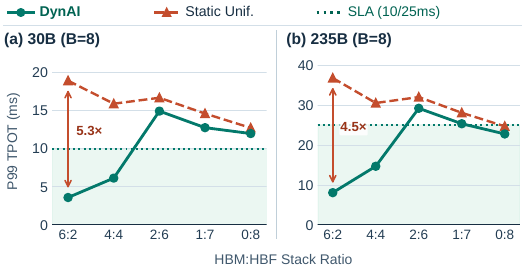}
\caption{SLA-constrained HBM:HBF selection reversal at $B{=}8$. Static Uniform overestimates P99 TPOT by up to $5.3\times$, falsely disqualifying SLA-compliant \texttt{6:2} and \texttt{4:4} stacks and obscuring the \texttt{1:7} $<$ \texttt{2:6} channel-parallelism inflection.}
\label{fig:sla}
\end{figure}

\begin{itemize}
\item \textbf{Exact Ranking and Tight Absolute Error:} Across all four models, \textsc{DynAI} achieves \textbf{100\% exact Mean and P99 TPOT ranking match} against held-out traces. Mean TPOT error stays within $0.0\%$--$2.5\%$ across all four stack ratios on \texttt{Qwen3-235B}, and within $-6.9\%$ to $+0.9\%$ on \texttt{DeepSeek-V3}, matching P99 TPOT within $\pm 2.8\%$ on balanced and flash-heavy tiers (Table~\ref{tab:holdout} and Fig.~\ref{fig:hbf_fidelity}). By contrast, Static Uniform errs by $+124\%$ to $+446\%$ on P99 TPOT, predicting $37.33$\,ms instead of $6.84$\,ms on 235B \texttt{6:2}.
\item \textbf{Non-Monotonic Channel-Parallelism Crossover and SLA Reversal:} Once HBM capacity falls below the active expert working set at \texttt{2HBM:6HBF}, moving to \texttt{1HBM:7HBF} \emph{lowers} TPOT---from $26.21$ to $23.23$\,ms on 235B and from $14.24$ to $12.22$\,ms on 30B---because the extra HBF stack expands flash channel parallelism (Fig.~\ref{fig:hbf_fidelity}). Under strict 10\,ms or 25\,ms P99 TPOT SLAs in Fig.~\ref{fig:sla}, Static Uniform inflates 30B \texttt{6:2} latency from $3.60$\,ms to $18.93$\,ms, falsely disqualifying SLA-compliant \texttt{6:2} and \texttt{4:4} stacks and inverting hardware procurement decisions.
\end{itemize}

\subsection{Tiered HBM--HBF Cross-Dimensional Coupling and Co-Design Limits}
\label{sec:eval_hbf_coupling}

\begin{figure*}[t]
\centering
\includegraphics[width=\textwidth]{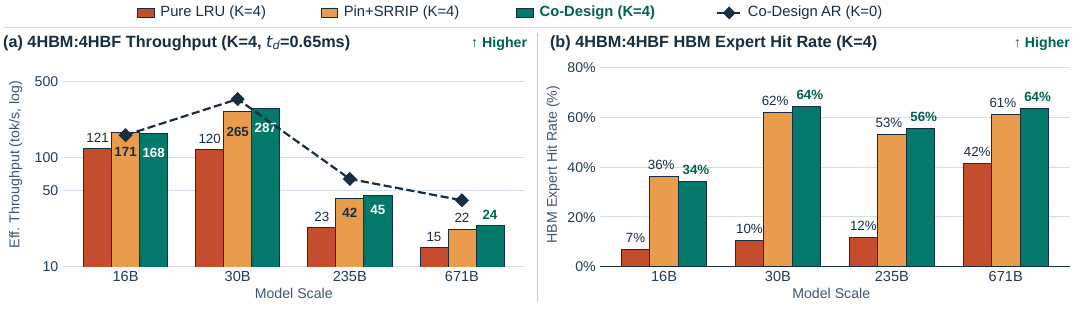}
\caption{HBM--HBF \textbf{C1} ($\text{SpecDec}\times\text{MoE}$) cache-policy ablation at \texttt{4HBM:4HBF} with $K{=}4$ and $t_{\text{draft}}{=}0.65$\,ms. (a)~Absolute effective throughput alongside Co-Design autoregressive ($K{=}0$) baselines. (b)~Co-design recovers $+22$--$54$\,pp HBM expert hit rate, yet cold-expert HBF fetches still keep $K^*{=}0$ on 30B--671B at \texttt{4HBM:4HBF}.}
\label{fig:c1_policy}
\end{figure*}

\begin{figure*}[t]
\centering
\includegraphics[width=\textwidth]{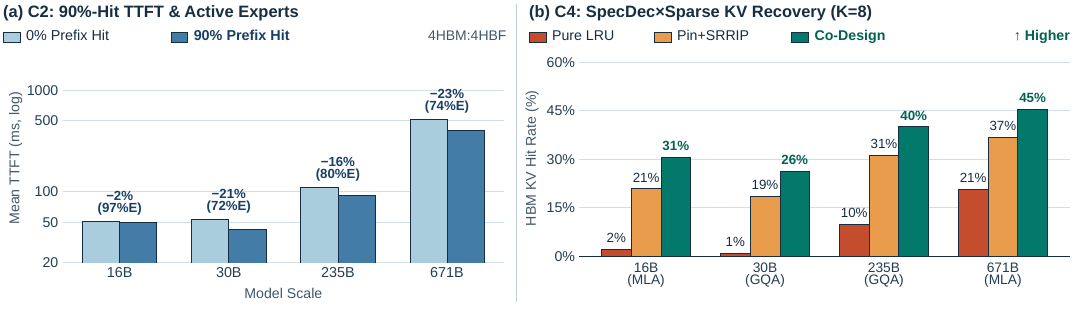}
\caption{HBM--HBF \textbf{C2} and \textbf{C4} cross-scale coupling from 16B to 671B. (a)~\textbf{C2} at \texttt{4HBM:4HBF}: a 90\% prefix hit still activates $72\%$--$97\%$ of experts, capping TTFT reduction at $-2.4\%$ to $-22.5\%$ due to 99.5\%--100\% HBF bank queueing. (b)~\textbf{C4} under tight HBM at $K{=}8$: Co-Design boosts KV hit from $0.9\%$ to $26.3\%$ on 30B, $9.9\%$ to $40.0\%$ on 235B, and $20.8\%$ to $45.3\%$ on 671B MLA, cutting HBF KV traffic by $26\%$--$34\%$.}
\label{fig:c2_c3_c4}
\end{figure*}

We next evaluate cross-dimensional couplings \textbf{C1--C4} across all three cache policies---Pure LRU, Pin+SRRIP, and Co-Design---while accounting for serial draft latency $K \cdot t_{\text{draft}}$ (Fig.~\ref{fig:c1_policy}, Fig.~\ref{fig:c2_c3_c4}, and Table~\ref{tab:hbf_c1_c2}).

\begin{table*}[t]
\centering
\caption{HBM--HBF Downstream Case Study: Cross-Scale C1 Policy Decomposition at \texttt{4HBM:4HBF} ($t_{\text{draft}}{=}0.65$\,ms), Exact 4-Tier $K^*$, and C2 90\%-Hit Waterfall}
\label{tab:hbf_c1_c2}
\scriptsize
\setlength{\tabcolsep}{3.4pt}
\resizebox{\textwidth}{!}{%
\begin{tabular}{@{}lccccccc@{}}
\toprule
\textbf{Model (Exp. Size)} & \textbf{Pure LRU ($K{=}4$)} & \textbf{Co-Design ($K{=}4$)} & \textbf{Co-Des AR ($K{=}0$)} & \textbf{Hit Gain} & \textbf{Exact Co-Des $K^*$ (6:2 / 4:4 / 2:6 / 1:7)} & \textbf{C2 90\%-Hit TTFT ($\Delta$)} & \textbf{C2 Bank Q. / Wt. GB\textsuperscript{$\dagger$}} \\
\midrule
16B DS-V2L (16\,MB) & 121\,tok/s (1.13$\times$) & \textbf{168\,tok/s} (1.04$\times$) & 161.4\,tok/s & $+27.3$\,pp & $0\ /\ 8\ /\ 8\ /\ 8$ & 50.0\,ms ($-2.4\%$) & 99.6\% / 248.9\,GB \\
30B Qwen3 (9\,MB) & 120\,tok/s (0.41$\times$) & \textbf{287\,tok/s} (0.83$\times$) & 345.9\,tok/s & $+54.0$\,pp & $0\ /\ 0\ /\ 4\ /\ 4$ & 42.1\,ms ($-21.4\%$) & 99.5\% / 207.8\,GB \\
235B Qwen3 (18\,MB) & 23\,tok/s (0.42$\times$) & \textbf{45\,tok/s} (0.70$\times$) & 63.9\,tok/s & $+43.8$\,pp & $0\ /\ 0\ /\ 2\ /\ 4$ & 92.5\,ms ($-15.8\%$) & 100.0\% / 461.1\,GB \\
671B DS-V3 (42\,MB) & 15\,tok/s (0.44$\times$) & \textbf{24\,tok/s} (0.59$\times$) & 40.7\,tok/s & $+22.0$\,pp & \textbf{$0\ /\ 0\ /\ 0\ /\ 0$} & 400.3\,ms ($-22.5\%$) & 100.0\% / 2000.0\,GB \\
\bottomrule
\end{tabular}}
\\[2pt]
\raggedright\scriptsize \textsuperscript{$\dagger$}Cumulative 32-request $\times$ 8-layer window HBF weight read bytes, accounting for $99.8\%$--$99.99\%$ of total HBF traffic.
\end{table*}

\begin{itemize}
\item \textbf{C1 Policy Decomposition and Optimal Draft Horizon $K^*$:} Under \texttt{4HBM:4HBF}, Pure LRU degrades SpecDec to $0.41\times$--$0.44\times$ of autoregressive throughput on 30B--671B models. Deploying Co-Design recovers $+22.0$ to $+54.0$\,pp of HBM expert hit rate and lifts absolute SpecDec throughput by $+39\%$ on 16B, $+139\%$ on 30B, and $+60\%$ on 671B (Table~\ref{tab:hbf_c1_c2}). On 16B, co-design accelerates both speculative execution, from $121$ to $168$\,tok/s, and the autoregressive baseline, from $107.2$ to $161.4$\,tok/s, so absolute throughput rises sharply even as the relative speedup narrows from $1.13\times$ to $1.04\times$. Even under full co-design, $K^*$ depends strongly on expert footprint and HBM share: on 235B, $K^*{=}0$ at \texttt{6:2} and \texttt{4:4} while $K^*{=}2$--$4$ delivers $1.09\times$--$1.15\times$ gains on flash-heavy \texttt{2:6} and \texttt{1:7}; on 671B with 42\,MB experts, rejected-token cold-expert fetches force \textbf{$K^*{=}0$ across all four tiers} under both Pin+SRRIP and Co-Design.
\item \textbf{C2 TTFT Ceiling and C3/C4 KV Co-Design:} At 90\% prefix hit on \texttt{4HBM:4HBF}, HBF bank queueing accounts for $99.5\%$--$100.0\%$ of TTFT because weight fetches dominate $99.8\%$--$99.99\%$ of flash traffic, capping TTFT reduction at $-2.4\%$ to $-22.5\%$ and leaving 671B TTFT at $400.3$\,ms with $190.5$ of $256$ experts active. Under \textbf{C3} at 90\% prefix hit on \texttt{2HBM:6HBF}, co-design lifts GQA KV hit rate from $0.0\%$ to $32.5\%$ on 30B and $26.8\%$ on 235B, whereas 671B MLA's compact 18.4\,KB pages naturally sustain $89.0\%$ KV hit. Under \textbf{C4} at tight HBM and $K{=}8$, Verify Cache Bypass rescues KV hit across all four scales and cuts HBF KV traffic by $26.3\%$--$34.2\%$ (Fig.~\ref{fig:c2_c3_c4}(b)).
\end{itemize}

\section{Related Work}
\label{sec:related}

Table~\ref{tab:related} compares \textsc{DynAI} against representative LLM workload generators, serving simulators, and memory-offloading systems.

\begin{table}[t]
\centering
\caption{Qualitative Comparison Against Prior LLM Simulation Frameworks}
\label{tab:related}
\scriptsize
\setlength{\tabcolsep}{2.8pt}
\resizebox{\columnwidth}{!}{%
\begin{tabular}{@{}lccccccc@{}}
\toprule
\textbf{Framework} & \textbf{MoE} & \textbf{Pfx} & \textbf{Sp.} & \textbf{SD} & \textbf{4-D Cpl.} & \textbf{Low-Res 671B} & \textbf{HBM--HBF} \\
\midrule
Vidur~\cite{agrawal2024vidur} & -- & -- & -- & -- & -- & -- & -- \\
ServeGen~\cite{xiang2026servegen} & -- & Req & -- & -- & -- & -- & -- \\
STAGE~\cite{man2026stage} & Hist & -- & -- & -- & -- & Graph & -- \\
ServeTwin~\cite{park2026servetwin} & Stat & \checkmark & -- & -- & -- & Model & -- \\
BLIS~\cite{guhathakurta2027blis} & -- & \checkmark & -- & -- & -- & CPU & -- \\
TokenSim~\cite{wu2025tokensim} & Hist & \checkmark & -- & -- & -- & CPU & -- \\
SAS~\cite{zhou2026sas} & -- & -- & \checkmark & -- & -- & -- & -- \\
LLMServingSim2~\cite{cho2025llmservingsim2} & Pol & \checkmark & -- & -- & -- & -- & Hetero \\
\textbf{\textsc{DynAI}} & \textbf{\checkmark} & \textbf{\checkmark} & \textbf{\checkmark} & \textbf{\checkmark} & \textbf{\checkmark} & \textbf{3090 (671B)} & \textbf{\checkmark} \\
\bottomrule
\end{tabular}}
\\[2pt]
\raggedright\scriptsize Abbreviations: Pfx=Prefix, Sp.=Dynamic Sparse Attn, SD=SpecDec (incl.\ rejected tokens), 4-D Cpl.=explicit cross-dimensional coupling, Hist=static i.i.d.\ histogram, Pol=routing policy abstraction.
\end{table}

\textbf{Request-Level and Analytical Serving Simulators.} Vidur~\cite{agrawal2024vidur} profiles operator runtimes to predict serving throughput, while ServeGen~\cite{xiang2026servegen} characterizes and synthesizes realistic multi-turn production request arrival traces. BLIS~\cite{guhathakurta2027blis} achieves rapid CPU-only serving planning via globally fitted analytical basis functions, and TokenSim~\cite{wu2025tokensim} models discrete-event batching and prefix caching on CPUs. These frameworks excel at request scheduling and operator-level modeling but do not extract or couple token-level MoE routing, dynamic sparse KV page selection, and rejected-token SpecDec verification from evolving 235B--671B weights.

\textbf{Symbolic Graph and Architecture-Level Simulators.} STAGE~\cite{man2026stage} synthesizes Chakra execution graphs for large-scale distributed clusters built on ASTRA-sim~\cite{won2023astrasim2} and models MoE traffic via static Expert Activation Histograms. As shown in Section~\ref{sec:eval_pure_hbm}, however, i.i.d.\ histogram sampling misses request-topic concentration and temporal stickiness, leaving substantial EP tail-latency errors on frontier MoE models. ServeTwin~\cite{park2026servetwin} and LLMServingSim~2.0~\cite{cho2025llmservingsim2} extend architectural simulation to disaggregated and heterogeneous serving, while SAS~\cite{zhou2026sas} synthesizes event-based KV cache behavior specifically for sparse attention. \textsc{DynAI} is complementary: it supplies the missing \emph{model-behavior acquisition and 4-D conditional synthesis layer} that can drive SimAI~\cite{wang2025simai}, ASTRA-sim, or heterogeneous memory controllers.

\textbf{Low-Resource Offloading and Speculative / Sparse Systems.} FlexGen~\cite{sheng2023flexgen}, LLM-in-a-Flash~\cite{alizadeh2024llminflash}, and PowerInfer~\cite{song2024powerinfer} run large models on constrained GPUs via weight/KV offloading or sparsity, but target inference serving rather than extracting exact $O(N)$ Block-LSE sparse traces, target Top-32 logits, and coupled MoE routes for system simulation. Similarly, StreamingLLM~\cite{xiao2024streamingllm}, Quest~\cite{tang2024quest}, NSA~\cite{yuan2025nsa}, EAGLE~\cite{li2024eagle}, and Medusa~\cite{cai2024medusa} advance sparse attention and speculative decoding algorithms; \textsc{DynAI} captures their cross-dimensional hardware interactions in a unified CAD workflow.

\section{Discussion and Conclusion}
\label{sec:conclusion}

\subsection{Limitations and Future Work}
\label{sec:threats}

We note four scope boundaries of the current framework that point to future extensions:
\begin{enumerate}
\item \textbf{Calibration Workload Scope:} Our calibration pools cover agentic and coding workloads. Domains with markedly different syntax or conversational entropy, such as creative writing or multilingual translation, require re-running Stage~1 calibration on target prompts.
\item \textbf{Offline Rejected-Token Transfer:} Depth-stratified hooks and \texttt{M2-Sticky-Local} accurately reproduce rejected-token behavior on validated checkpoints, but applying those depth trends to 235B and 671B models assumes transferability across scales until matched frontier draft checkpoints become locally available.
\item \textbf{Joint RDMA and HBF Queueing:} In the current evaluation, tiered HBM--HBF sweeps isolate per-package memory contention without simultaneously coupling inter-node RDMA traffic into flash bank queues; full joint multi-node simulation is our next step.
\item \textbf{Serving-Stack Replay at 671B:} Single-pass disk replay on 671B \texttt{DeepSeek-V3} uses on-policy responses from a version-locked serving endpoint, with kernel and rounding drift bounded by Table~\ref{tab:models}.
\end{enumerate}

\subsection{Actionable Guidelines for System Architects}
\label{sec:guidelines}

Our cross-scale findings yield three practical guidelines for LLM architecture and simulation teams:
\begin{enumerate}
\item For pure-HBM multi-GPU EP simulation, replace uniform and i.i.d.\ histogram routing with topic- and stickiness-conditioned surrogates, and avoid proportional scaling for prefix-cached MoE prefill.
\item For tiered HBM--HBF systems, pair static hot-expert pinning with scan-resistant SRRIP, Shared-Prefix KV reservation, and SpecDec Verify Cache Bypass as a baseline before drawing hardware conclusions.
\item As MoE expert footprints scale to 18--44\,MB under FP8, unpruned speculative decoding becomes counter-productive at balanced HBM:HBF ratios unless paired with routing-aware draft pruning.
\end{enumerate}

\subsection{Conclusion}
\label{sec:concl_final}

We presented \textsc{DynAI}, a low-resource dynamic behavior acquisition and conditionally coupled synthesis framework for frontier 16B--671B LLM system simulation. Combining empirically grounded acquisition guardrails, $O(N)$ Triton Block-LSE kernels, consumer-GPU FP8 streaming extractors, and a fast pure-CPU conditional-DAG surrogate, \textsc{DynAI} decouples internal model behavior from hardware timing engines without datacenter profiling overhead. Across pure-HBM multi-GPU clusters, \textsc{DynAI} cuts 671B EP P99 step-latency error to $-2.3\%$ versus $-44.2\%$ under uniform routing and $-11.9\%$ under decoupled histograms, while preserving 100\% configuration-ranking fidelity across tiered HBM--HBF sweeps over a $42\times$ parameter span.

\bibliographystyle{IEEEtran}
\bibliography{refs}

\end{document}